# Evolutionary optimization of micromagnet geometry for balancing spin qubit performance and addressability

Taewook Kim, Jonginn Yun,[†] and Dohun Kim[*]

NextQuantum Center, Department of Physics and Astronomy, and Institute of Applied Physics, Seoul National University, Seoul 08826, Korea

[†] Current affiliation: Department of Applied Physics, Stanford University
[*] Contact author: dohunkim@snu.ac.kr (D. Kim)

**ABSTRACT**. As micromagnet-assisted electric-dipole spin resonance (EDSR) is extended to larger silicon spin-qubit arrays, micromagnet geometry becomes increasingly important for balancing qubit performance and individual addressability. In this study, we optimize micromagnet geometries for a multiple quantum dot array to maximize the quality factor Q, defined as the product of the Rabi frequency and dephasing time, subject to addressability constraints. Using an evolutionary algorithm, two representative optimized geometries are identified: the first achieves a maximum Q of 10.4 and provides nearly position-insensitive performance across the array, with a tolerance area of 6800 $nm^2$ in which $Q \geq 10$ is maintained. The other reaches a maximum Q of 370 near designated qubit positions at the expense of positional tolerance, with the $Q \geq 10$ tolerance area reduced to 67 $nm^2$. These results suggest a possible approach for balancing performance and addressability in micromagnet-assisted EDSR and demonstrate the applicability of evolutionary algorithms to micromagnet geometry optimization.

## I. INTRODUCTION.

Electron spins confined in gate-defined silicon quantum dots are being actively investigated as a platform for quantum information processing because of their long coherence times, small device footprint, and compatibility with semiconductor fabrication technologies [1,2]. Recent experiments demonstrated single- and two-qubit gate fidelities exceeding 99% [3], including those in devices fabricated using standard semiconductor tooling in a 300-mm foundry environment [4]. High-fidelity operation has also been extended to temperatures at 1 K, for which single-qubit Clifford gate fidelities of up to 99.85% and a two-qubit gate fidelity of 98.92% have been reported [5].

Electron spins in quantum dots are commonly controlled by implementing electric-dipole spin resonance (EDSR) [6]. In micromagnet-assisted EDSR, an inhomogeneous magnetic field converts electrically driven electron motion into an effective oscillating magnetic field, which enables local spin rotations, while spatial variations in the longitudinal field can spectrally separate neighboring qubits [7,8]. This approach has been employed in multiqubit silicon processors [9] and was recently demonstrated in devices fabricated using an industrial 300 mm process with monolithically integrated micromagnets [10]. Micromagnet-assisted EDSR was also implemented in a two-dimensional 2 × 2 silicon quantum dot array to demonstrate addressable control of all four spins [11]. Although alternative control schemes, including EDSR mediated by intrinsic spin–orbit coupling and exchange-based control, can eliminate the need for micromagnets [12,13], micromagnet-assisted EDSR, which remains a well-established approach for silicon electron-spin qubits, offers engineered local addressability [14,15] and experimentally demonstrated high-fidelity control [16,17]. As micromagnet-assisted EDSR is extended to larger multiqubit arrays, exploring a broader range of geometries may provide additional flexibility in balancing qubit performance and individual addressability.

Previous efforts to optimize micromagnet geometry have often focused on varying dimensions within predefined shapes [14,18]. In this study, we employed an evolutionary algorithm to optimize the micromagnet geometry for a linear spin qubit array, considering a diverse range of geometric configurations within the optimization search space. Our goal was to achieve high qubit performance while maintaining sufficient addressability for multiqubit operation. The optimization was guided by the value of the quality factor Q, defined as the product of the Rabi frequency and the dephasing time, while an addressability condition, which requires the difference in driving frequencies to exceed 100 MHz, was imposed. The optimization revealed two distinct regimes. In one regime, the spatial distribution of Q is relatively uniform near the qubit array, thus providing a broad tolerance area of 6800 $nm^2$ over which $Q \geq 10$ is maintained, while the maximum Q is relatively modest at approximately 10.4. In the other regime, in which Q exhibits multiple peaks associated with individual qubits, the maximum value of Q is much higher at approximately 370, although the area in which $Q \geq 10$ is only approximately 67 $nm^2$. These findings provide a basis for tailoring micromagnet designs to achieve an appropriate trade-off between qubit performance and addressability in micromagnet-assisted EDSR. The results additionally demonstrate the utility of evolutionary algorithms for optimizing the geometry of the micromagnet.

## II. METHODS

The theoretical framework for evaluating the Rabi frequency and dephasing time in micromagnet-based EDSR is first described. In micromagnet-based EDSR, the applied electric field induces the spatial oscillation of an electron, which is converted by the magnetic field gradient of the micromagnet into an effective oscillating transverse magnetic field [7,8]. When both the external electric field and the external magnetic field are applied along the z direction, as shown in Fig. 1(b), the Rabi oscillation frequency $f_R$ can be expressed as $f_R = \frac{g\mu_B}{2h} b_\perp \delta z$ [14,15], where $g$ denotes the g-factor, and $\mu_B$ and $h$ are the Bohr magneton and Planck constant, respectively. Here, $b_\perp$ is the magnitude of the transverse magnetic field gradient along the z direction, and $\delta z$ is the amplitude of the electron displacement induced by the gate voltage during EDSR. In evaluating $f_R$, we assumed sufficiently small electron displacement to linearize the transverse magnetic field in position and to ensure that the resulting oscillating field provides a weak resonant drive within the rotating wave approximation. The corresponding resonance occurs when the driving frequency matches the Larmor frequency $f_L = \frac{g\mu_B}{h}|B_z|$, which is directly proportional to the magnitude of the principal magnetic field component $|B_z|$ within the linear Zeeman approximation.

In addition to coherent spin driving, fluctuations in the position of the electron cause the longitudinal magnetic field to fluctuate, thereby causing spin dephasing [19,20]. Assuming that the electron is confined to the yz plane of the two-dimensional electron gas (2DEG), the corresponding dephasing time $T_2^*$ is given by $T_2^* = \frac{h}{\pi g \mu_B \sqrt{2}}(b_\parallel \delta r_{RMS})^{-1}$ [21,22], where $b_\parallel = \sqrt{(\partial B_z/\partial y)^2 + (\partial B_z/\partial z)^2}$ and $\delta r_{RMS}$ denotes the root-mean-square displacement of the electron from its mean position projected along the direction of the in-plane longitudinal magnetic field gradient. In evaluating $T_2^*$, we assumed that fluctuations in the quasi-static Gaussian position were linearly coupled to the longitudinal magnetic field gradient, while other dephasing mechanisms were neglected.

The quantities $f_L$, $f_R$, and $T_2^*$ were selected as relevant device characteristics because they can be estimated without a detailed device-specific model. Specifically, $f_L$ is determined directly from the local magnetic field, whereas $f_R$ and $T_2^*$ are estimated from the corresponding field gradients using simple models of electron displacement and position fluctuations [22]. Based on these quantities, Q was defined as the product of $f_R$ and $T_2^*$, whereas the qubit addressability was evaluated in terms of $\Delta f_L$, the minimum difference in $f_L$ among all qubits [23,24]. Here, $T_2^*$, rather than the Rabi decay time, $T_2^{Rabi}$, was used to define Q, because evaluating $T_2^{Rabi}$ generally requires additional assumptions about the noise spectrum and driven qubit dynamics [21,22]. This choice ensures that the resulting metric has greater generalizability with lesser dependence on a particular noise model. Thus, Q should be interpreted not as a direct estimate of the gate fidelity, but as a practical figure of merit for micromagnet optimization.

Although Q is defined using $T_2*$ rather than $T_2^{Rabi}$, it remains a useful metric for optimization toward improved qubit performance. If the drive-amplitude noise is neglected, under a simplified quasi-static detuning noise model, fluctuations in the position give rise to resonance frequency fluctuations that are proportional to $b_\parallel$ [22]. The major effect of the latter fluctuations on Rabi oscillations driven by the resonance is second order and suppressed by $f_R$, which scales as $f_R \propto b_\perp$ [25]. This gives $T_2^{Rabi} \propto b_\perp/b_\parallel^2$ [22]. As optimizing Q has the effect of increasing $b_\perp$ and decreasing $b_\parallel$, we regard Q as a reasonable figure of merit for optimizing the qubit fidelity.

The linear expression for $f_R$ used here is obtained within a perturbative regime in which the magnetic field gradient only weakly modifies the coupled spin-orbital states [7,26]. Accordingly, the proportionality of $f_R$ to $b_\perp$ may not remain valid for arbitrarily large gradients [26]. A sufficiently large transverse field gradient strengthens the spin-orbital hybridization to modify the qubit eigenstates and the relevant electric dipole matrix element, and ultimately causes the simple relation between $b_\perp$ and $f_R$ to deviate from linearity [26]. Moreover, additional device-dependent effects—including microwave-induced heating or photon-assisted tunneling [24], drive-induced frequency shifts and a nonlinear response [27,28], as well as the excitation of valley-orbital states accompanied by enhanced decoherence [29]—may limit the driving strength of experimentally achievable $f_R$. In view thereof, we did not pursue further increases in $b_\perp$ once a sufficiently large transverse gradient was obtained. Consistent with this consideration, and informed by previous experimental demonstrations of silicon spin qubit control [9,24], we decided to impose a limit of 10 MHz on $f_R$ when calculating Q, as higher values predicted by the linear model would not necessarily translate into corresponding improvements in practical device performance.

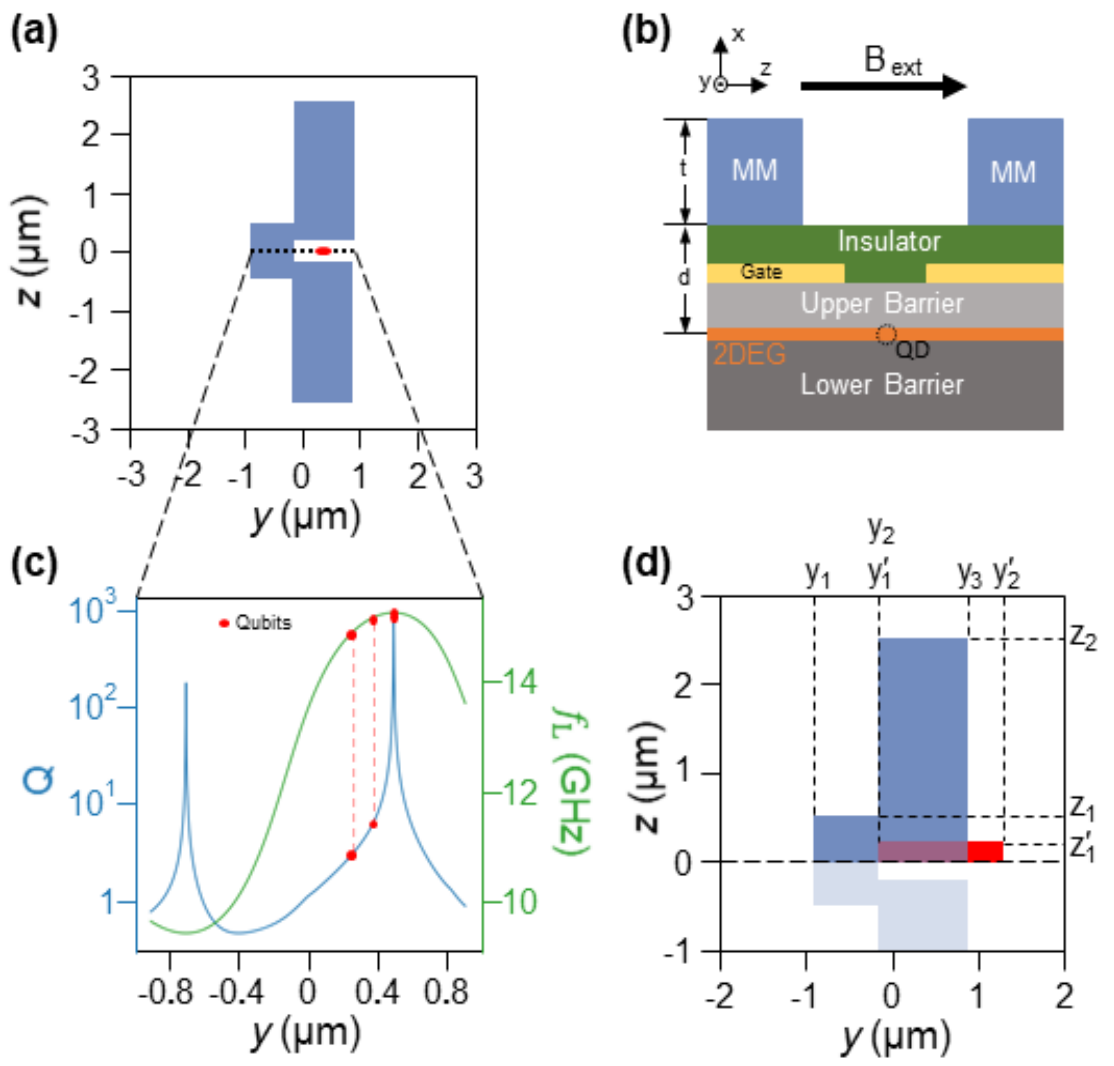

FIG. 1. (a) Design of the reference micromagnet. The blue region indicates the micromagnet, and the red ellipse indicates the position of the qubit array. (b) Schematic cross-sectional view of the device in the zx plane. Here, t denotes the thickness of the micromagnet, and d denotes the vertical separation between the micromagnet and two-dimensional electron gas (2DEG) in which the quantum dot (QD) is formed. (c) The quality factor Q, defined as the product of the Rabi frequency and the dephasing time, and the Larmor frequency $f_L$, are both evaluated along the dotted line shown in Fig. 1(a). The red dots indicate the optimal positions of the three qubits. (d) Parameterization of micromagnet geometry. For z>0, the micromagnet is defined as the blue region, parameterized by y and z, with the red region, parameterized by y′ and z′, removed. The full geometry is obtained by reflection about the z=0 plane.

Figure 1(a) illustrates the reference micromagnet, which adopts a bridged micromagnet geometry similar to those employed previously [14,15]. The micromagnet is placed above the device, as shown in Fig. 1(b), and an external magnetic field of 0.4 T is applied along the +z direction. In the simulations, the micromagnet is assumed to be composed of cobalt, and the device is assumed to be based on a silicon heterostructure [15,30]. Throughout the analysis, t, $\delta z$, and $\delta r_{RMS}$ are assigned constant values of 150 nm, 1 nm, and 0.25 nm, respectively, whereas d is varied. For the reference design, d is set to 150 nm, consistent with the geometric scales considered in previous micromagnet design studies [15,23,24].

Micromagnetic simulations were performed using MuMax3, a GPU-accelerated finite-difference micromagnetic simulation package that numerically solves the Landau–Lifshitz–Gilbert equation [31,32]. The micromagnet was discretized into 8×512×512 computational cells, and the EdgeSmooth parameter was set to 8. These values ensure that the micromagnet geometry has nanometer-scale resolution in the in-plane directions while the retained grid dimensions are powers of two for efficient FFT-based magnetostatic field calculations. The magnetization of each cell was initially oriented along the z direction. To model a cobalt micromagnet, the saturation magnetization, exchange stiffness, and uniaxial anisotropy constant were set to 1.467 MA/m, 30 pJ/m, and 0.41 $MJ/m^3$, respectively [33–35]. The equilibrium magnetization was configured by minimizing the total magnetic energy. The magnetic field was subsequently calculated from the equilibrium magnetization distribution. Each computational cell was treated as a magnetic dipole, and the total magnetic field at a given position was derived by superposing the dipolar fields generated by all cells. Spatial gradients of the magnetic field were evaluated using the central finite difference method with a step size of 1nm.

The three positions in Fig. 1(c) were chosen to form a linear qubit array with a pitch of 120 nm. $f_R$ at the three qubit positions (from left to right), are 12.11, 12.41, and 12.43 MHz, respectively. The corresponding $f_L$, 14.854, 15.128, and 15.219 GHz, respectively, yield $\Delta f_L$ of 91 MHz. This frequency separation is more than seven times $f_R$ at the three qubit positions, thereby providing considerable qubit addressability [23,24]. Accordingly, $f_R$ of 10 MHz is used to calculate Q according to the definition introduced above. The corresponding $T_2^*$, 0.273, 0.597, and 91.618 μs, give Q values of 2.88, 5.97, and 916.18, respectively. Although the rightmost qubit, located near the position optimized for single-qubit operation, has a relatively high Q, this factor decreases rapidly with increasing distance from the aforementioned optimal position, causing those of the other two qubits to decrease to below 10. The limited spatial extent of the favorable operating region observed in the conventional design motivated the exploration of alternative micromagnet geometries for multiqubit operation, and led us to parameterize the micromagnet geometry and systematically optimize the resulting design space.

A micromagnet geometry suitable for multiqubit operation was devised with the aid of an evolutionary algorithm. A key advantage of these algorithms is that they do not require gradient information [36], which enables a broad range of numerically evaluable design metrics to be optimized under prescribed constraints through appropriate definitions of the objective function and constraints [37]. As illustrated in Fig. 1(d), the micromagnet geometry was parameterized as a piecewise constant profile along the y direction, with its lateral boundaries and vertical levels specified by the y and z coordinates, respectively. For the reference micromagnet geometry, the base and gap profiles were parameterized using $N_{base} = 2$ and $N_{gap} = 1$, respectively, where $N_{base}$ and $N_{gap}$ denote the numbers of piecewise-constant sections defining the respective profiles. The initial population was generated by randomly sampling geometric parameters and subsequently evolved over successive generations.

Based on this parameterization, Q values of each candidate design were evaluated on the 2DEG plane, with a minimum frequency separation of $\Delta f_L \geq 100$ MHz imposed as an addressability constraint. This threshold was chosen in accordance with the 10 MHz limitation applied to $f_R$ in the calculation of Q, and was expected to provide sufficient frequency separation relative to $f_R$ for selectively addressing neighboring qubits. The lateral position of the qubit array was then determined to maximize the minimum Q among the qubits while satisfying this constraint. At each generation, parents were selected using a combination of elitism and tournament selection. First, a fixed fraction of the designs with the highest Q values was retained as elite candidates. Additional parents were chosen from the remaining population through tournament selection [38]. In each tournament, two designs were randomly sampled, and the design with the higher Q was chosen as the parent. The elite designs were carried over unchanged to the next generation, whereas the remaining population was generated through crossover between randomly paired parents. Specifically, offspring were generated using the BLX-α scheme [39], in which each parameter was sampled from an interval extending beyond the range defined by the corresponding values of the two parents. The population size was set to 100, and the optimization was performed over 100 generations, which was sufficient to achieve convergence. The elitism ratio and the BLX-α parameter were set to 5% and 0.3, respectively, to balance the preservation of high performing candidates with population diversity during crossover. Repeated evaluation, selection, and crossover allowed the population to progressively evolve toward designs with higher Q values, and the best performing candidate was selected as the starting geometry for the subsequent simplification and refinement procedure.

After the evolutionary optimization, we performed an additional refinement step to simplify the micromagnet geometry while preserving its performance. Small protrusions and narrow gaps that had only a minor influence on the Q values at the qubit array sites were manually removed, thereby reducing the number of geometric parameters. The remaining parameters were then locally reoptimized to compensate for the performance variation introduced by this simplification. Specifically, Gaussian perturbations with a standard deviation of 5 nm were independently applied to the geometric parameters, and each proposed update was accepted or rejected according to the same objective criterion used in the main evolutionary optimization. This perturbation and evaluation procedure was repeated until the simplified geometry recovered the performance and addressability achieved before the refinement step. The final geometry thus contained fewer geometric sections while preserving the performance characteristics of the evolutionary optimization result.

## III. RESULTS

Two distinct optimization configurations were considered, both with the micromagnet–2DEG separation fixed at d = 100 nm, which corresponds to a relatively shallow 2DEG to provide greater control over the magnetic field gradient [15]. The first configuration was designed to enhance the robustness against variations in the qubit position. For this design, the geometric parameterization initially employed $N_{base} = 4$ and $N_{gap} = 4$, which allows for greater geometric complexity than the reference design without substantially increasing the fabrication complexity. Following the evolutionary optimization, the geometry was refined to $N_{base} = 3$ and $N_{gap} = 1$. In addition, rather than optimizing Q at the nominal qubit position, the objective was evaluated at a position displaced by z = 10 nm to enhance the robustness against variations in qubit placement. Based on the behavior of Q near the qubit array, we refer to this design as the “broad sweet spot design.”

The second configuration was primarily used to optimize the performance rather than the robustness. For this design, $N_{base} = 20$ and $N_{gap} = 20$ were initially employed to enable a more complex micromagnet profile and, consequently, greater control over the magnetic field gradient, at the cost of increased fabrication complexity. The subsequent refinement reduced the parameterization to $N_{base} = 6$ and $N_{gap} = 5$. In contrast to the robustness-oriented design, Q was evaluated directly at the nominal qubit positions during optimization. Based on the behavior of Q in the environment surrounding the qubit array, we refer to this design as the “multimodal sweet spot design.”

## A. Broad sweet spot design

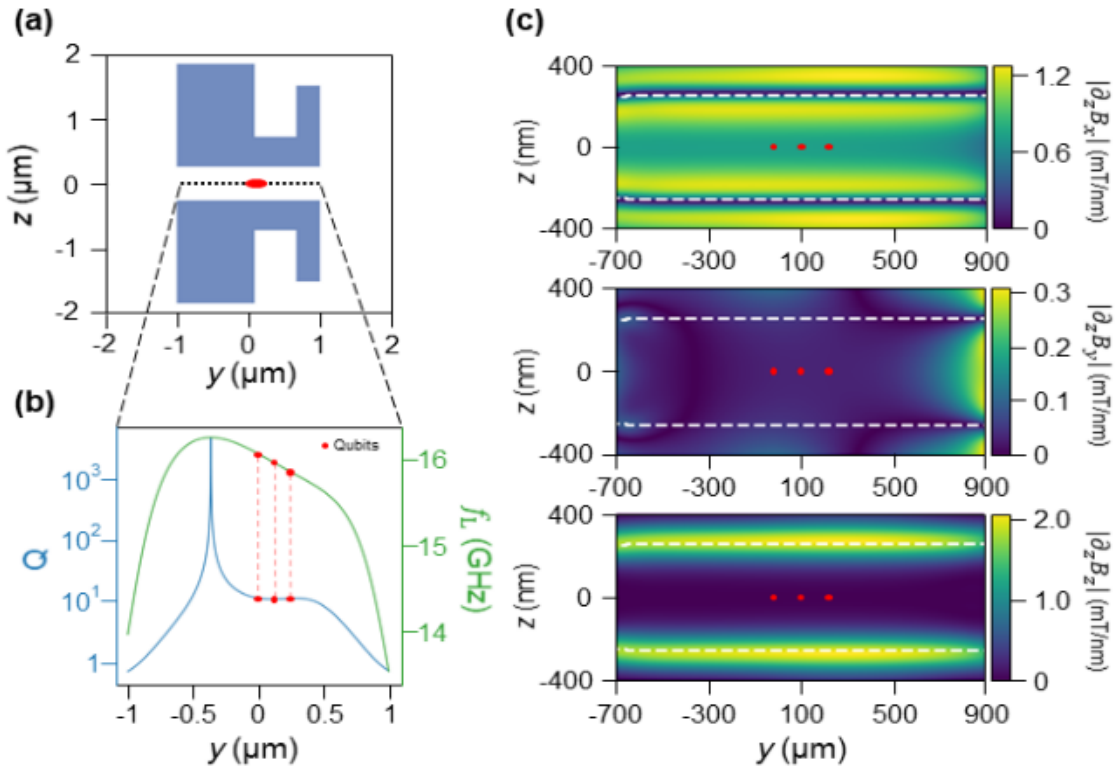

FIG. 2. (a) Design of the micromagnet for the broad sweet spot design. The red ellipse indicates the position of the qubit array. (b) Q plotted on a logarithmic scale, and $f_L$, both evaluated along the dotted line shown in Fig. 2(a). The red dots indicate the optimal placement of a linear three qubit array. (c) Magnitudes of the stray field gradient generated by the micromagnet. The white dashed lines indicate the outline of the micromagnet.

Figure 2(a) shows a representative micromagnet geometry resulting from the robustness-oriented optimization, which is designed to indicate the broad sweet spot. As shown in Fig. 2(b), the qubits are spread across a broad region in which Q has largely stabilized and $f_L$ varies quasi-linearly. Increasing Q would require suppression of the longitudinal magnetic field gradients, $|\partial_y B_z|$ and $|\partial_z B_z|$, to prolong $T_2^*$, while maintaining sufficiently large transverse gradients, $|\partial_z B_x|$ and $|\partial_z B_y|$, to achieve sufficiently high $f_R$. These requirements introduce two trade-offs associated with $|\partial_y B_z|$. First, Ampère's law imposes a direct relation between $|\partial_y B_z|$ and $|\partial_z B_y|$, leading to an inherent trade-off between $f_R$ and $T_2^*$: increasing the gradient enhances $f_R$ but shortens $T_2^*$, and vice versa. A second trade-off arises between $T_2^*$ and qubit addressability. Because $f_L$ is determined by $B_z$, the difference in $B_z$ between adjacent qubits directly determines the separation between their driving frequencies. Therefore, lowering $|\partial_y B_z|$ to improve $T_2^*$ also reduces the variation in $B_z$ along the y direction of the qubit array, which decreases the frequency separation and hence the qubit addressability.

In the optimized design, $|\partial_y B_z|$ approaches the minimum gradient required for addressability, approximately 0.03 mT/nm, which corresponds to $f_L$ separation of approximately 100 MHz for a qubit pitch of 120 nm. This nearly constant gradient produces the quasi-linear $f_L$ profile shown in Fig. 2(b). Because Ampère's law requires $|\partial_z B_y|$ to be equal to $|\partial_y B_z|$, $|\partial_z B_x|$ is enhanced to maintain $f_R$ near the imposed 10 MHz limit. In addition, the geometrical symmetry suppresses $|\partial_z B_z|$ to nearly zero, which means that $T_2^*$ is predominantly determined by $|\partial_y B_z|$. The resulting capped $f_R$ and nearly uniform $T_2^*$ give rise to a broad region in which Q undergoes only slight variation in the region that includes the qubit positions. The spatial distributions of the relevant magnetic field gradients are shown in Fig. 2(c).

As a result, the three qubits exhibit $f_L$ of 16.055, 15.953, and 15.851 GHz, $f_R$ of 10.23, 10.18, and 10.13 MHz, $T_2^*$ of 1.088, 1.048, and 1.075 μs, and Q values of 10.88, 10.48, and 10.75, respectively. These results demonstrate that the broad sweet spot design enables all three qubits to deliver comparable performance while maintaining the required level of qubit addressability.

The broad operating region in Fig. 2(b) is also advantageous in terms of scalability. For example, adding a fourth qubit to the left of the array with the same 120 nm pitch yields $f_L$ of 16.147 GHz, $f_R$ of 10.26 MHz, $T_2^*$ of 1.295 μs, and Q of 12.95. Although the resulting $\Delta f_L$ falls below the prescribed threshold owing to the presence of the fourth qubit, it remains at a considerable value of 92 MHz. Thus, the additional qubit can be accommodated without substantially degrading the performance, illustrating the potential of the broad sweet spot geometry for scalable multiqubit operation.

## B. Multimodal sweet spot design

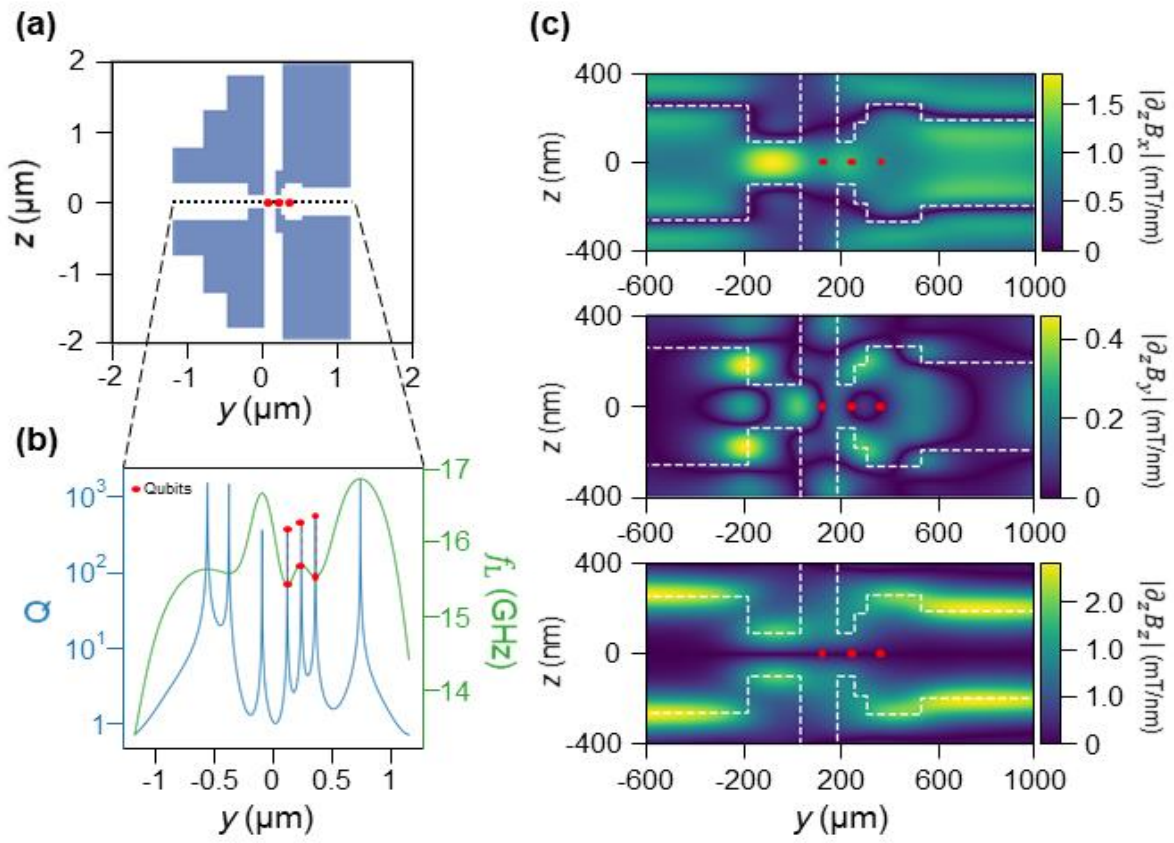

FIG. 3. (a) Design of the micromagnet for multimodal sweet spot. The red dots indicate the position of the qubit array. (b) Q plotted on a logarithmic scale, and $f_L$, both evaluated along the dotted line shown in Fig. 3(a). The red dots indicate the optimal placement of a linear three qubit array. (c) Magnitudes of the stray field gradient generated by the micromagnet. The white dashed lines indicate the outline of the micromagnet.

Figure 3(a) shows a representative geometry of a micromagnet obtained from the performance-oriented optimization, which generates multiple localized sweet spots. In this design, the qubits are approximately positioned at local maxima of Q that simultaneously lie near extrema of the $f_L$ profile. As in the broad sweet spot design, the trade-off between $f_R$ and $T_2^*$ imposed by Ampère's law remains. However, the trade-off between the dephasing performance and qubit addressability is substantially alleviated in this regime. Because the $f_L$ profile is nonmonotonic across the qubit array, the local value $|\partial_y B_z|$ at each qubit position is no longer directly related to the difference in $f_L$ between neighboring qubits. Consequently, $|\partial_y B_z|$ can approach zero at the qubit positions while maintaining sufficient frequency separation [Figs. 3(b) and 3(c)].

For $f_R$, $|\partial_z B_y|$ remains small, whereas $|\partial_z B_x|$ is optimized to maintain $f_R$ above the imposed 10 MHz maximum that was used to calculate Q. For the $T_2^*$, both $|\partial_y B_z|$ and $|\partial_z B_z|$ are strongly suppressed at the qubit positions owing to the local extrema of the $f_L$ profile and the symmetry of the micromagnet geometry, respectively. As a result, the total longitudinal magnetic field gradient in the yz plane, $b_\parallel$, becomes very small, which substantially prolongs $T_2^*$.

The three qubits [in Fig. 3(b) from left to right] exhibit $f_L$ of 15.421, 15.694, and 15.527 GHz and $f_R$ of 14.35, 16.58, and 11.63 MHz, respectively. The corresponding $T_2^*$—37.376, 44.953, and 54.779 μs—yield Q values of 373.76, 449.53, and 547.79, respectively. These values, which are tens of times larger than those obtained with the broad sweet spot design, demonstrate the performance advantage of the multimodal sweet spot geometry.

Unlike the broad sweet spot design, which provides a spatially extended operating region, the multimodal sweet spot design relies on a discrete set of localized Q peaks. Scaling this architecture would therefore require an increasing number of sites with a high Q while maintaining adequate qubit spacing and satisfying individual addressability requirements. Unfortunately, adherence to these conditions for larger array sizes would require a magnetic field with an increasingly complex configuration. Thus, despite the substantially higher local performance offered by the multimodal sweet spot design, extending this performance advantage to larger qubit arrays poses additional scaling challenges.

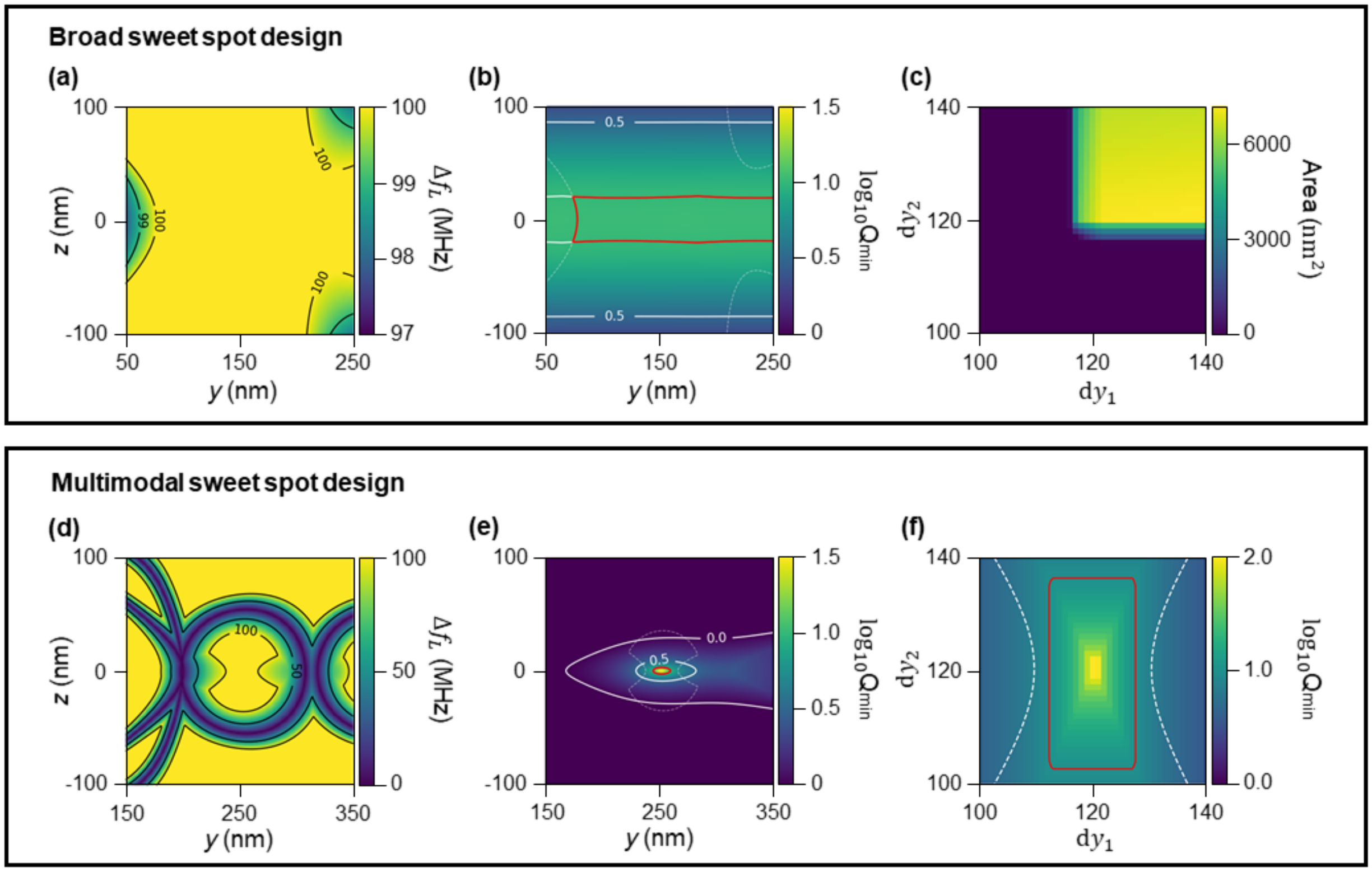

FIG. 4. (a, d) Differences in the Larmor frequency $\Delta f_L$ among the three qubits as a function of the position of the center qubit for the broad and multimodal sweet spot designs, respectively. (b, e) Minimum Q across the qubit array $Q_{min}$ as a function of the position of the center qubit. The pseudocolor maps show the minimum Q, while the dashed contours indicate the addressability threshold of $\Delta f_L = 100$ MHz. The regions enclosed by the red contours correspond to the tolerance region, defined by $Q_{min} \geq 10$ and $\Delta f_L \geq 100$ MHz. (c) Tolerance area of the center qubit as a function of the two nearest neighbor interqubit distances $dy_1$ and $dy_2$. (f) Pseudocolor map of $Q_{min}$ as a function of $dy_1$ and $dy_2$. The red contour denotes $Q_{min} = 10$, and the dashed contours denote $\Delta f_L = 100$ MHz. All pseudocolor plots are clipped to the displayed color scale ranges.

## C. Robustness

Figures 4(a–c) present the results for the broad sweet spot design, whereas Figs. 4(d–f) show the corresponding results for the multimodal sweet spot design. Figures 4(a) and 4(d) illustrate the robustness of the addressability against displacement for the two respective regimes. In Fig. 4(a), the addressability of the broad sweet spot design is highly robust against displacement in the yz plane. For displacements of up to ±100 nm along either the y or z direction, most of the considered region satisfies the addressability threshold of 100 MHz. Even in regions that do not satisfy this criterion, the reduction in addressability is relatively small, with the value remaining above 98 MHz. In this regime, the addressability is directly determined by the magnetic field gradient $|\partial_y B_z|$, as discussed above. As shown in Fig. 3(c), $|\partial_z B_y|$, which is equivalent to $|\partial_y B_z|$, remains nearly constant in the vicinity of the qubit array. Consequently, displacement of the qubit array produces only a minor variation in addressability.

In comparison, Fig. 4(d) shows that the multimodal sweet spot design provides a substantially smaller region of robust addressability. Only a small region satisfies the 100 MHz addressability threshold, and outside this region, the addressability decreases rapidly and can approach zero depending on the displacement. The degradation of the addressability can be understood by separately considering the displacements along the y and z directions. In the multimodal configuration, neighboring qubits are positioned alternately at local minima and maxima of the $f_L$ profile. Under a displacement along the y direction, $f_L$ of qubits that are initially located at maxima decreases, whereas that of qubits located at minima increases, thereby reducing the frequency difference between neighboring qubits. For a displacement along the z direction, the difference between the extrema of the $f_L$ profile decreases as the profile becomes smoother, likewise degrading addressability.

Figures 4(b) and 4(e) show the minimum Q among the qubits and the resulting combined tolerance region as functions of the qubit array displacement. In this study, we define the tolerance region as the region in which the difference in $f_L$ exceeds 100 MHz and the minimum Q among the qubits remains above 10. As shown in Fig. 2(c), the magnetic field gradient generated by the broad sweet spot design is nearly homogeneous along the y direction in the vicinity of the qubit array. Consequently, Q, which is determined by the local magnetic field gradients, depends predominantly on the z position. Because the broad sweet spot design was optimized at z = 10 nm as discussed above, Q decreases relatively gradually with displacement along the z direction. Combined with the weak dependence on the y displacement, this results in a broad sweet spot region with an area of 6793 $\mathrm{nm}^2$, elongated primarily along the y direction.

In contrast, the multimodal sweet spot design yields a substantially narrower combined tolerance region, with an area of only 67 $\mathrm{nm}^2$ in the yz plane. As indicated by the magnetic field gradient distributions in Fig. 3(c), $\left|\partial_z B_y\right|$ is highly sensitive to displacement along the y direction, whereas $\left|\partial_z B_y\right|$ is strongly affected by displacement along the z direction in the multimodal sweet spot regime. Consequently, the magnitude of the relevant magnetic field gradient, $b_{\parallel}$, increases rapidly with spatial displacement away from the optimized qubit position. Because this rapid increase enhances dephasing and thereby reduces Q, the high Q regime is confined to a very limited spatial region.

Figures 4(c) and 4(f) show the effect of variations in the interqubit spacing when the position of the center qubit is fixed, in terms of the tolerance area for the broad sweet spot design and the minimum Q for the multimodal sweet spot design, respectively. Here, $dy_1$ denotes the distance between the left and center qubits, whereas $dy_2$ denotes that between the center and right qubits. For the broad sweet spot design [Fig. 4(c)], the tolerance area exhibits a quasi-discrete dependence on the interqubit distances. When both $dy_1$ and $dy_2$ exceed 120 nm, the tolerance area remains larger than 6000 $\mathrm{nm}^2$. In contrast, when either distance becomes smaller than 120 nm, the tolerance area rapidly collapses to zero. In this regime, Q constraint has little influence on the tolerance area because of its broad extent in the y direction, whereas addressability is the dominant limiting factor. Because $\left|\partial_y B_z\right|$ remains nearly constant in the vicinity of the qubit array, reducing the interqubit spacing directly decreases the difference in $f_L$ between neighboring qubits. The broad sweet spot design is optimized such that an interqubit spacing of approximately 120 nm provides the minimum frequency separation required to satisfy the 100 MHz addressability criterion. Therefore, reducing either $dy_1$ or $dy_2$ to below this value lowers the corresponding difference in $f_L$ to less than 100 MHz, which, in turn, results in the disappearance of the combined tolerance region. These results indicate an asymmetric tolerance to fabrication-induced variations in the interqubit spacing, with deviations toward larger spacings being less detrimental than those toward smaller spacings.

For the multimodal sweet spot design, we instead examined the minimum Q among the three qubits as a function of the interqubit spacing while also considering the 100 MHz addressability criterion, as shown in Fig. 4(f). This metric is more relevant in this regime because the multimodal design prioritizes qubit performance under the assumption that the qubits are positioned close to their target locations. Over the relevant range of interqubit spacings, the region satisfying Q criterion lies entirely within the 100 MHz addressable region. As shown in Fig. 3(b), as each qubit is positioned near a local extremum of its $f_L$ along the y direction, the frequency differences between neighboring qubits are relatively insensitive to small variations in the positions. Consequently, the allowable variations in interqubit spacing are determined by Q criterion. The minimum Q decreases as either $dy_1$ or $dy_2$ deviates from the optimal spacing of 120 nm. The ranges over which $\mathrm{Q} \geq 10$ is maintained, approximately ±7 nm for $dy_1$ and ±16 nm for $dy_2$, are consistent with the widths of the corresponding peaks at Q=10 in Fig. 3(b). Although the $\mathrm{Q} \geq 10$ criterion allows some fabrication tolerances, realizing the performance advantage of the multimodal sweet spot design over that of its broad sweet spot counterpart requires substantially higher Q and, consequently, more precise control of the interqubit spacing.

The fabrication robustness was assessed by considering 1,000 samples with Gaussian errors in the geometry parameter, and, by assuming a standard deviation of 5 nm, we evaluated the performance and addressability of each sample at the intended qubit position of the nominal design. For the broad sweet spot, 89.7% of the samples satisfied both criteria, $\mathrm{Q} \geq 10$ and $\Delta f_L \geq 100$ MHz, whereas only 64.1% of the samples met these criteria for the multimodal sweet spot. These results indicate that, under the assumed fabrication-error model, the broad sweet spot is more robust to geometric variations than the multimodal sweet spot.

## IV. DISCUSSION AND CONCLUSION

This study demonstrated the effectiveness of evolutionary algorithms for micromagnet design in a linear array comprising three qubits. By maximizing the quality factor Q, defined as the product of the dephasing time $T_2^*$ and the Rabi frequency $f_R$, while accounting for qubit addressability, we obtained two optimized designs that address the trade-off between robustness and performance through distinct approaches. Here, the tolerance area was defined as the region satisfying $Q \geq 10$ and an addressability criterion of $\Delta f_L \geq 100$ MHz along the qubit array.

The first design exhibits a robust sweet spot characterized by Q with a broad, nearly uniform profile for which $T_2^* \geq 1\ \mu s$ and $f_R$ is approximately 10 MHz across the qubit array, with a tolerance area of approximately 6800 $nm^2$. The broad sweet spot regime exhibited considerable robustness against both qubit array displacement and fabrication-induced variations. These advantages suggest that this design may be more amenable to implementation in realistic devices, subject to further refinement and experimental validation.

Beyond its robustness to fabrication and placement variations, the broad sweet spot may offer additional advantages at the architecture level. The extended operating region could facilitate similar Rabi frequencies and gate times across multiple qubits, which may be advantageous for architectures employing partially shared control resources [40]. The spatially extended driving region may also relax constraints on the precise electron position during spin manipulation, which could be beneficial in architectures where qubits are operated at multiple positions along a transport channel [41,42].

In contrast, the second design achieves considerably longer $T_2^*$ within a substantially narrower sweet spot area characterized by multiple peaks in the Q profile. In this case, $T_2^* \geq 30\ \mu s$ while $f_R$ higher than 10 MHz is maintained at the qubit sites, with a tolerance area of approximately 70 $nm^2$. The multimodal sweet spot regime requires substantially tighter control over qubit placement and fabrication accuracy to fully exploit its enhanced local performance. Accordingly, its significance does not necessarily lie in providing an immediately implementable operating regime; instead, this regime highlights the potential optimization of the micromagnet geometry to mitigate the trade-off between qubit performance and addressability and to shape the spatial distribution of high-performance operating regions.

If the required fabrication and placement accuracy can be achieved, shuttling-based architectures with dedicated manipulation zones may provide a way to circumvent the scalability constraint [41]. Considering that spin operations can in principle be confined to selected positions along the transport path, uniform high-performance operation throughout the device may be unnecessary. Conversely, the rapid performance degradation outside the localized high-performance region may itself be useful for probing the spatial sensitivity. In particular, it could provide a controlled setting for studying the effect of qubit positioning errors on qubit performance.

This study also highlights the potential of evolutionary algorithms as a useful optimization framework for micromagnet design. Although the present work focused on a three-qubit linear array, the same approach may be extendable to larger qubit systems, with additional computational resources enabling the optimization of micromagnet geometries for four or more qubits. Furthermore, by modifying the parameterization scheme to accommodate asymmetric micromagnet geometries, the method could in principle be generalized to more general two-dimensional qubit arrays. Another possible direction would be an extension of the optimization framework by modifying the objective function and associated constraints. For example, the fabrication robustness could be incorporated as an additional design criterion in future studies to improve the tolerance of optimized micromagnet structures to fabrication induced variations and thereby facilitate their implementation in practical devices.

## ACKNOWLEDGMENTS

This work was supported by grants from the National Research Foundation of Korea (NRF) funded by the Korean Government [Ministry of Science and ICT (MSIT)] (Grants RS-2023-00283291, RS-2023-NR077112, RS-2024-00413957, and Quantum Technology R&D Leading Program (Quantum Computing) (Grant RS-2024-00442994)), and a core center program grant funded by the Ministry of Education (No. 2021R1A6C101B418). This research was conducted as part of an R&D project supported by SDT Inc. This work was supported by Global Research Cluster program of Samsung Advanced Institute of Technology. We thank Yonguk Song and Hanseo Sohn for helpful discussions on experimental and fabrication considerations relevant to the simulations, and Chanung Park for maintaining the computational environment and providing technical support.